\documentclass[a4paper,11pt]{article}
\usepackage{pos}
\usepackage{bm}
\usepackage{lipsum}
\newcommand{\pTHat}{\hat{p}_{T}}

\graphicspath{{images/}}

\title{Hard Photons as Standard Candles of Centrality in Small Systems}
\author*[a]{Robert Dolan}
\onbehalf{on behalf of the JETSCAPE Collaboration}

\affiliation[a]{Wayne State University,\\
  42 W Warren, Detroit, MI 48201, USA}

\emailAdd{rfdolan@wayne.edu}
\abstract{
One of the primary biases in event classification for small-system ($p/\mathrm{d+A}$) collisions is thought to be depletion of the energy available for soft production by hard scatterings in high activity events. 
This may potentially mask any real suppression or enhancement in the nuclear modification factor $R_{p/\mathrm{d\,A}}$. 
In this work, the X-SCAPE framework is used to simulate $\mathrm{d+Au}$ collisions at top RHIC energy and compare with recent PHENIX data. 
In particular, we investigate the production of high-$p_T$ pions and direct photons with event activity and establish a baseline for the effects of centrality bias on $R^{\pi^0}_{dA}$.
We extend our existing hard-soft framework to allow for multiple hard scatterings, while enforcing exact energy-momentum conservation between the soft and hard sectors. 
Hard photons are produced in the initial state, in hard scattering, and in final state radiation.
This work presents the first simulation of a $p/\mathrm{d+A}$ collision with correlated soft and hard production mechanisms, multiple hard binary collisions, and exact energy-momentum conservation.
}

\FullConference{13th International Conference on Hard and Electromagnetic Probes of High-Energy Nuclear Collisions (HardProbes2026)\\
21-26 June 2026\\
Nashville, Tennessee, USA\\}

\begin{document}
\maketitle

%%%%%%%%%%%%%%%%%%%%%%%%%%%%%%
\section{Introduction}
%QGP presence in small systems but Absence of Jet Quenching

%Centrality Bias

%Recent phenix methodology

%Process dependent bias

Flow-like correlations observed in high multiplicity $p+p$ and small ($x+\mathrm{A}$) collision systems strongly suggest the formation of QGP droplets in small systems \cite{Khachatryan_long_range_near_side_angular_correlations_pp_2010, Chatrchyan_Observation_of_long-range_2013, Abelev_Long-range_angular_correlations_2013, Aidala_Creation_of_QGP_Droplets_w_3_Geometries_2018}.
However, a prominent phenomenological rebuttal remains: the absence of jet modification.
This is most often quantified by the nuclear modification factor,
\begin{equation}\label{eq:R_AB_def_2}
    \left.R_{x\mathrm{A}}^{h,\mathrm{jet}}\right|_{\mathrm{cen\%}} = \frac{1}{\langle N_\mathrm{coll}\rangle }
    \frac{\left.Y^{h,\mathrm{jet}}_{x\mathrm{A}}\right|_{\mathrm{cen\%}}}{Y^{h,\mathrm{jet}}_{pp}},
\end{equation}
where $\left.Y^{h,\mathrm{jet}}_{x\mathrm{A}}\right|_{\mathrm{cen\%}}$ is the per-event yield in a given centrality class, $Y^{h,\mathrm{jet}}_{pp}$ is the same for $p+p$ at the same $\sqrt{s}$, and $\langle N_\mathrm{coll}\rangle$ is the average number of binary collisions \cite{Miller:2007_Glauber_modeling}.

To calculate $R_{x\mathrm{A}}$ in small systems, experiments typically estimate $\langle N_\mathrm{coll}\rangle$ from a Glauber model fit to the $\mathrm{A}$-side multiplicity or transverse energy at far rapidity \cite{Adler_Centrality_Dependence_of_pi0_and_eta_Production_2007, Roland:2014_Heavy-ion_collisions_at_the_LHC}.
Charged hadron and jet $R_{x\mathrm{A}}$ at the LHC \cite{ALICE:2012mj, CMS:2016_charged_particle_nuclear_mod_PbPb_and_pPb, Aad_Centrality_and_Rapidity_Dependence_of_inclusive_jet_production_2015}, as well as $R_{x\mathrm{A}}^{\pi^0}$ at RHIC \cite{Adler_Absence_of_Suppresion_2003}, are consistent with unity for data integrated over centrality, and jet quenching in $p+\mathrm{Pb}$ has been constrained to less than 1.4\% at the LHC \cite{ATLAS:2022_Storng_constraints_on_Jet_quenching_in_Centrality_Dependent_pPb}.
Furthermore, recent \textsc{JETSCAPE} calculations show that leading partons exit the region of QGP formation within $\sim 2$ fm/c, leaving little time for energy loss \cite{Soudi_Soft_Hard_Framework_2025}.

QGP signatures are expected only in the highest activity small systems.
ATLAS has previously observed suppression of jets in central $p+\mathrm{Pb}$ events, however, this was offset by a roughly equal enhancement in peripheral events and no modification was observed in the centrality-integrated sample \cite{Aad_Centrality_and_Rapidity_Dependence_of_inclusive_jet_production_2015}.
This surprising result is broadly understood as a bias in centrality classification where the presence of a hard probe depletes the energy available for soft, far-rapidity particle production. 
This depletion in particle production leads to the misclassification of central events as peripheral \cite{Kordell_Color_Transparency_or_Energy_Conservation_2018}, which naturally influences the $\langle N_{\mathrm{coll}}\rangle$ used to normalize $R_{x\mathrm{A}}$.

To mitigate this bias, PHENIX proposed replacing the Glauber $\langle N_\mathrm{coll}\rangle$ with $N_\mathrm{coll}^\mathrm{EXP} (p_T) = Y^\gamma_{\mathrm{d\,Au}}(p_T)/Y^{\gamma}_{pp}(p_T)$, measured from direct photons, which experience no final-state medium effects \cite{Abdulameer_Disentangling_Centrality_Bias_2025}.
For $\pi^0$ mesons, Eq.~\ref{eq:R_AB_def_2} becomes
\begin{align}\label{eq:double_ratio_RdAu}
    \left.R_{\mathrm{d\,Au}}^{\pi^0}(p_T)\right|_{\mathrm{cen}\%} 
    % &= 
    % \frac{1}{\langle N_\mathrm{coll}^\mathrm{EXP} (p_T) \rangle}
    % \frac{\left.Y^{\pi^0}_{\mathrm{d\,Au}}(p_T)\right|_{\mathrm{cen\%}}}
    % {Y^{\pi^0}_{pp}(p_T)}
    % \\
    &=
    \frac{
    \left.\left(Y^{\pi^0}_{\mathrm{d\,Au}}(p_T)
    /
    Y^{\gamma}_{\mathrm{d\,Au}}(p_T)\right)\right|_{\mathrm{cen\%}}}
    {Y^{\pi^0}_{pp}(p_T)
    /
    Y^{\gamma}_{pp}(p_T)}. 
\end{align}
If the $\pi^0$ and $\gamma$ yields are biased equally, the bias cancels in the double ratio, and any remaining deviation from unity is attributable to final-state effects.
With this method, PHENIX reports a $\sim\!20\%$ suppression of the $\pi^0$ yield in central $\mathrm{d+Au}$ collisions with no compensating enhancement in peripheral events \cite{Abdulameer_Disentangling_Centrality_Bias_2025}.

This technique assumes that the production of hard photons and pions bias far-rapididty yields to the same extent.
However, a high-$p_T$ pion will come from a higher momentum parton, and thus extracts more energy from the nucleon than a prompt photon with the same kinematics.
Moreover, prompt photons are produced predominantly in the hard scattering without fragmentation, while high-$p_T$ pions are generated from the fragmentation of colored partons which produces additional particles across rapidity.
These differing production mechanisms may alter the soft-hard correlations underlying the centrality bias, leaving an uncanceled bias in Eq.~\ref{eq:double_ratio_RdAu}.

In this work, we use the \textsc{X-SCAPE} framework to simulate $\mathrm{d+Au}$ collisions at $\sqrt{s_{NN}}=200$ GeV and test whether direct photons and $\pi^0$ mesons experience the same centrality bias.
We extend the existing soft-hard framework \cite{Soudi_Soft_Hard_Framework_2025} to allow multiple hard binary collisions in an event while enforcing exact energy-momentum conservation between the soft and hard sectors.
Hard photons are produced in the initial state, in the hard scattering, and in final-state radiation.
Since no final-state energy loss is included, any deviation of Eq.~\ref{eq:double_ratio_RdAu} from unity in our simulations indicates a residual bias.
%%

%%%%%%%%%%%%%%%%%%%%%%%%%%%%%%
\section{Model}
%Glauber
The initial geometry and $\mathrm{(3+1)D}$ collision dynamics are modeled using the \textsc{3d-Glauber} code package. 
Each nucleon has a Gaussian transverse spatial profile with width $\sqrt{B_G}$.
Nucleon-nucleon collisions occur with probability $P(\bm{b}_\perp) = 1 - \exp(-\sigma_{gg} T_{nn}(\bm{b}_\perp))$, where $T_{nn}(\bm{b}_\perp)$ is the nuclear overlap function, and $\sigma_{gg}$ is fixed by the inelastic nucleon-nucleon cross-section, $\sigma^{\mathrm{inel}}_{NN}=\int d^2b_\perp P(\bm{b}_\perp)$ \cite{Heinz:2011_energy_dependent_growth_of_the_nucleon_and_hydrodynamic_initial_conditions}.
%%

%Perturbative shower and Multiple scattering
When generating hard-triggered events, all hard scatterings are generated with Pythia and its multi-particle interaction (MPI) framework \cite{Bierlich_Pythia_physics_guide_2022,Sjöstrand_MPI_1987} within $\pTHat$-bins which constrain the transverse momentum of the hardest sub-process.
These bins are further divided into the set of QCD processes and prompt-photon-producing processes.
Each hard-triggered event contains at least one hard process, and independent secondary hard-processes are generated probabilistically based on the fraction of the total inelastic cross section the bin they are drawn from accounts for.
In most events, only one hard process occurs, and the remaining binary collisions are treated as soft inelastic collisions contributing to bulk production.
Initial state and final state radiation (ISR and FSR) are developed with the \textsc{I-Matter} \cite{Soudi_Soft_Hard_Framework_2025} and \textsc{Matter} \cite{Kumar_Inclusive_jet_and_hadron_suppression_2023,Majumder_Incorporating_space-time_within_medium-modified_jet-event_generators_2013, Cao_Majumder_Nuclear_modification_of_leading_hadrons_and_jets_2020, Cao_Multistage_Monte_Carlo_simulartion_of_jet_modification_2017} generators respectively, and partons are fragmented together with the hard beam remnants via Pythia \cite{Andersson_Parton_fragmentation_and_string_dynamics_1983,Sjöstrand_Jet_fragmentaion_of_muultiparton_configuration_1984}.
%%

%Soft hard correlations and soft production
Soft-hard correlations follow from the hot spot structure of each wounded nucleon and momentum conservation.
Each nucleon consists of three valence quark hot spots, whose momentum fractions are sampled from the valence PDF, and one gluon hot spot carrying the remaining momentum \cite{Shen_Longitudinal_dynamics_and_particle_production_2022}. 
The energy-momentum of each hard initiating parton is subtracted from a random, sufficiently energetic hot spot, and nucleons wounded by a hard process cannot participate in further soft interactions. 
The remaining hot spot pairs form soft strings whose endpoints decelerate as $dP^\mu = -T^{\mu\nu}d\Sigma_\nu$ with $T^{\mu\nu} = \mathrm{diag}(\sigma, \sigma, \sigma, -\sigma)$ \cite{Shen_Schenke_2018}, depositing energy which engenders source terms for hydrodynamic evolution with MUSIC. 
Hadrons are produced via Cooper-Frye particlization \cite{Cooper:1974_comment_on_single_particle_distribution_in_hydro}, then re-scatter and decay in the SMASH afterburner \cite{Weil_Particle_production_and_equilibrium_...SMASH_2016}. 
Remnants of purely soft nucleons travel down the beam line with a reduced rapidity loss and also contribute source terms to the hydrodynamic fields \cite{Shen_Longitudinal_dynamics_and_particle_production_2022}, while those generated from a hard process fragment with their corresponding FSR shower to conserve color. 

%%%%%%%%%%%%%%%%%%%%%%%%%%%%%%
\section{Results and Discussion}
\begin{figure}[h]
    \centering
    \includegraphics[width=0.95\linewidth]{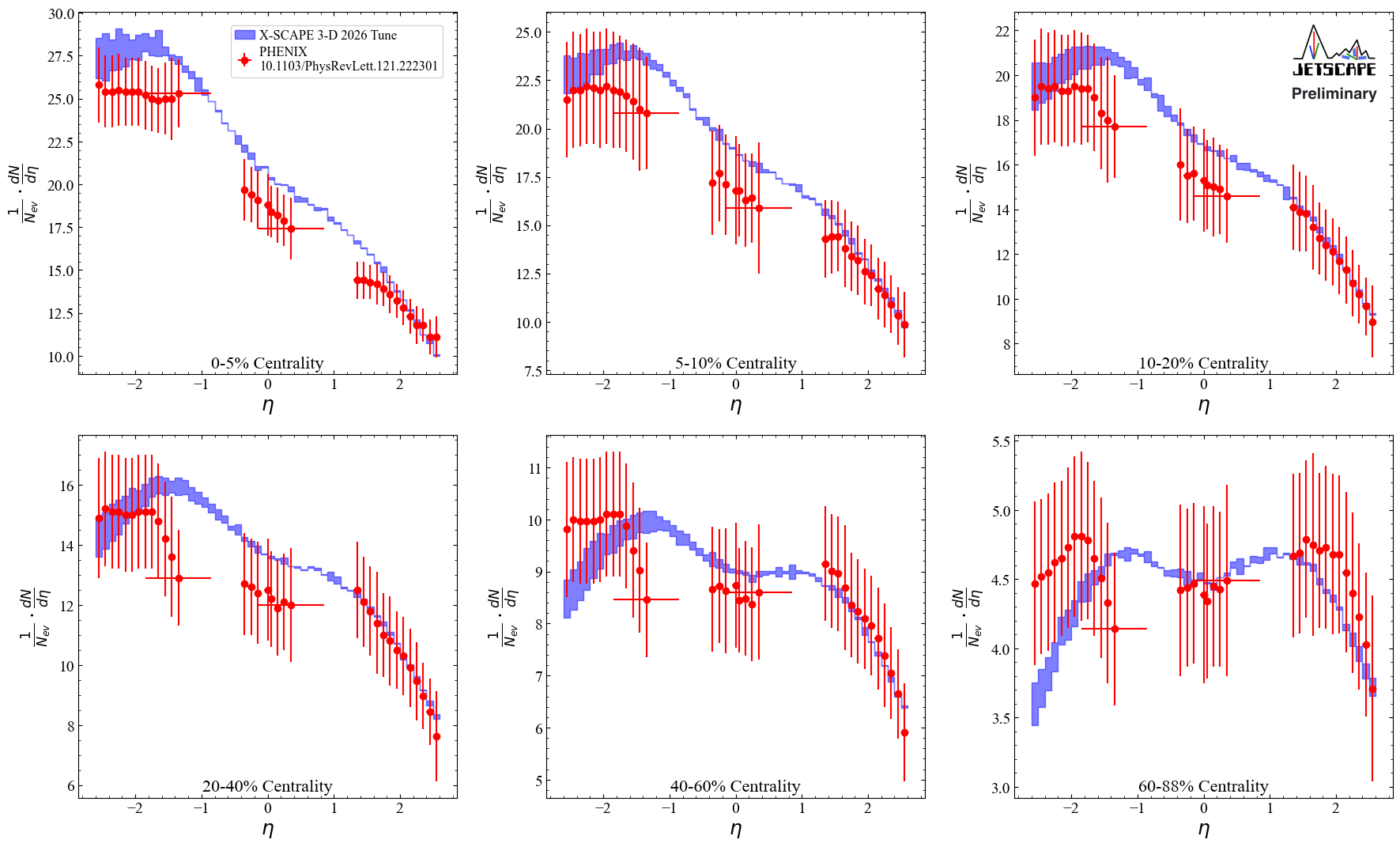}
    \caption{Preliminary charged particle distributions for minimum bias events by centrality class compared to PHENIX data \cite{PHENIX:2018_eta_dist_of_particle_production_and_elliptic_flow}.}
    \label{fig:fig:soft_dist}
\end{figure}

%Soft Spectra
To establish centrality classes, we construct a minimum bias sample of events consisting of 2000 purely soft events where each freeze-out surface is over-sampled 100 times by the publicly available iSS particlization package.
Initial state and bulk parameters are drawn from the posteriors of a combined Bayesian calibration across system size at RHIC energy \cite{Mankolli_Longitudinal_Dynamics_of_Large_and_Small_Systems_2026}.
The resultant charged particle pseudorapidity distribution in the PHENIX detector is shown in Fig. \ref{fig:fig:soft_dist}.
The banded region bounds the two best parameter sets tried, representing the theoretical uncertainty in the analysis.
The charged particle distribution shows good agreement with data \cite{PHENIX:2018_eta_dist_of_particle_production_and_elliptic_flow} for all centralities, suggesting that our model correctly captures the centrality dependence of particle production across a wide rapidity region.

%Separate triggers and hard-triggred event generation
Not shown are the hard-triggered invariant yields for high-$p_T$ $\pi^0$ mesons ($Y^{\pi^0}$) and photons ($Y^\gamma$) for rapidity $|y|<0.35$ and $p_T\in[7.5,20]$ GeV. 
We reconstruct these yields from the cross-section-weighted sum of contributions from each $\pTHat$-bin using the same centrality classes shown in Fig. \ref{fig:fig:soft_dist}.
QCD- and prompt-photon-triggered hard processes provide the dominant contributions to $Y^{\pi^0}$ and $Y^\gamma$, respectively.
These yields are in fair agreement with data \cite{Abdulameer_Disentangling_Centrality_Bias_2025}, however, the statistical uncertainties are large for central event classes. 
Nonetheless, our simulator captures the hard portion of $Y^{\pi^0}$ and $Y^\gamma$ reasonably well with no energy loss for both $p+p$ and $\mathrm{d+Au}$ systems.
%%

%Ncoll ratio plot
\begin{figure}
    \centering
    \includegraphics[width=0.55\linewidth]{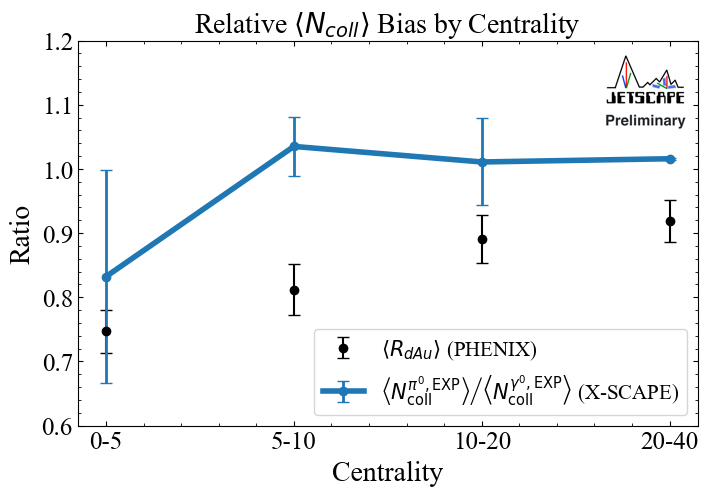}
    \caption{The ratio of the event- and $p_T$-averaged number of binary collisions for events containing pions ($N_\mathrm{coll}^{\pi^0,\,\mathrm{EXP}}$) and prompt photons ($N_\mathrm{coll}^{\gamma,\,\mathrm{EXP}}$), with $p_T\in[7.5,20]$ GeV and $|y|<0.35$, as a function of centrality. Data taken from \cite{Abdulameer_Disentangling_Centrality_Bias_2025}.}
    \label{fig:Ncoll_ratio}
\end{figure}

In the absence of energy loss, the yield of $\pi^0$ mesons scales as $Y_{\mathrm{d\,Au}}^{\pi^0}=N_\mathrm{coll}Y^{\pi^0}_{pp}$.
We therefore define $N_\mathrm{coll}^{\pi^0,\,\mathrm{EXP}}=Y_{\mathrm{d\,Au}}^{\pi^0}/Y^{\pi^0}_{pp}$ and relabel $N^{EXP}_\mathrm{coll}=N_\mathrm{coll}^{\gamma,\,\mathrm{EXP}}$ for clarity.
In the case of negligible energy loss Eq.~\ref{eq:double_ratio_RdAu} becomes 
\begin{equation}
    \left.\langle R_{\mathrm{d\,Au}}^{\pi^0}\rangle\right|_{\mathrm{cen\%}}
    = 
    \left.\frac{\langle N_\mathrm{coll}^{\pi^0, \, \mathrm{EXP}}  \rangle}{
    \langle N_\mathrm{coll}^{\gamma,\,\mathrm{EXP}} \rangle}\right|_{\mathrm{cen\%}}
\end{equation}
when averaged over $p_T$, and deviations from unity imply non-quenching contributions to $\langle R^{\pi^0}_{\mathrm{d,\,Au}}\rangle$.
Fig.~\ref{fig:Ncoll_ratio} shows this ratio as function of centrality calculated using the actual $N_\mathrm{coll}$ values from our simulations.
We observe an $\sim\!15\%$ suppression in the $0$ -- $5\%$ centrality bin, although the significance of this finding is unclear within our errors.  
Nonetheless, this serves as an indication of possible lingering centrality bias contributing to the recent observations of quenching at RHIC.

The differences between hard pion and prompt photon production are one possible source of any lingering bias. 
Prompt photons emerge directly from the hard vertex and do not generate an FSR shower.
Pions, however, are produced via fragmentation of hard shower partons that carry only a fraction of the shower-initiating parton's energy and momentum. 
When comparing the production of a hard pion to the production of a prompt photon with equal momentum, the pion is therefore likely to originate from a more energetic hard process than the photon.
The additional energy extracted from the nucleon will deplete bulk contributions to the forward particle yield \cite{Soudi_Soft_Hard_Framework_2025,Kordell_Color_Transparency_or_Energy_Conservation_2018}, which may lead to the misclassification of central events as peripheral and artificially lower the value of $\langle N_\mathrm{coll}^{\pi^0,\,\mathrm{EXP}}\rangle$ compared to $\langle N_\mathrm{coll}^{\gamma,\,\mathrm{EXP}}\rangle$.

%%%%%%%%%%%%%%%%%%%%%%%%%%%%%%
\section{Conclusions and Outlook}
%Quick summary paragraph and outlook touching on statistics
% \lipsum[1]

We have used the \textsc{X-SCAPE} framework to simulate $\mathrm{d+Au}$ collisions at RHIC and benchmark centrality bias in the $p_T$-averaged nuclear modification factor, $\langle R^{\pi^0}_\mathrm{d\, Au}\rangle$, without energy loss.
We find evidence of possible suppression in the $0$ -- $5\%$ centrality class of approximately $15\%$ due solely to centrality bias.
Furthermore, our model reasonably describes hard $\pi^0$ and direct photon yields, as well as charged particle distributions, for all centralities.
Our results thus suggest that events which produce a hard $\pi^0$ may develop different soft-hard correlations than those producing prompt photons.
This may result in uncanceled biases in the recent measurement of $R^{\pi^0}_\mathrm{d\,Au}$ by PHENIX \cite{Abdulameer_Disentangling_Centrality_Bias_2025} that could contribute substantially to the suppression they observe in central events.
This work is the first effort to simulate $\mathrm{d+Au}$ collisions with correlated soft and hard production mechanisms, multiple hard binary collisions, and exact energy-momentum conservation, and provides a baseline for disentangling centrality bias from final-state quenching.

\bibliographystyle{bibliography/JHEP}
\bibliography{bibliography/refs}

\providecommand{\href}[2]{#2}\begingroup\raggedright\begin{thebibliography}{10}

\bibitem{Khachatryan_long_range_near_side_angular_correlations_pp_2010}
{\scshape CMS} collaboration, \emph{{Observation of Long-Range Near-Side Angular Correlations in Proton-Proton Collisions at the LHC}}, \href{https://doi.org/10.1007/JHEP09(2010)091}{\emph{JHEP} {\bfseries 09} (2010) 091} [\href{https://arxiv.org/abs/1009.4122}{{\ttfamily 1009.4122}}].

\bibitem{Chatrchyan_Observation_of_long-range_2013}
{\scshape CMS} collaboration, \emph{{Observation of Long-Range Near-Side Angular Correlations in Proton-Lead Collisions at the LHC}}, \href{https://doi.org/10.1016/j.physletb.2012.11.025}{\emph{Phys. Lett. B} {\bfseries 718} (2013) 795} [\href{https://arxiv.org/abs/1210.5482}{{\ttfamily 1210.5482}}].

\bibitem{Abelev_Long-range_angular_correlations_2013}
{\scshape ALICE} collaboration, \emph{{Long-range angular correlations of $\rm \pi$, K and p in p-Pb collisions at $\sqrt{s_{\rm NN}}$ = 5.02 TeV}}, \href{https://doi.org/10.1016/j.physletb.2013.08.024}{\emph{Phys. Lett. B} {\bfseries 726} (2013) 164} [\href{https://arxiv.org/abs/1307.3237}{{\ttfamily 1307.3237}}].

\bibitem{Aidala_Creation_of_QGP_Droplets_w_3_Geometries_2018}
{\scshape PHENIX} collaboration, \emph{{Creation of quark{\textendash}gluon plasma droplets with three distinct geometries}}, \href{https://doi.org/10.1038/s41567-018-0360-0}{\emph{Nature Phys.} {\bfseries 15} (2019) 214} [\href{https://arxiv.org/abs/1805.02973}{{\ttfamily 1805.02973}}].

\bibitem{Miller:2007_Glauber_modeling}
M.~L. Miller, K.~Reygers, S.~J. Sanders and P.~Steinberg, \emph{{Glauber modeling in high energy nuclear collisions}}, \href{https://doi.org/10.1146/annurev.nucl.57.090506.123020}{\emph{Ann. Rev. Nucl. Part. Sci.} {\bfseries 57} (2007) 205} [\href{https://arxiv.org/abs/nucl-ex/0701025}{{\ttfamily nucl-ex/0701025}}].

\bibitem{Adler_Centrality_Dependence_of_pi0_and_eta_Production_2007}
{\scshape PHENIX} collaboration, \emph{{Centrality dependence of pi0 and eta production at large transverse momentum in s(NN)**(1/2) = 200-GeV d+Au collisions}}, \href{https://doi.org/10.1103/PhysRevLett.98.172302}{\emph{Phys. Rev. Lett.} {\bfseries 98} (2007) 172302} [\href{https://arxiv.org/abs/nucl-ex/0610036}{{\ttfamily nucl-ex/0610036}}].

\bibitem{Roland:2014_Heavy-ion_collisions_at_the_LHC}
G.~Roland, K.~Safarik and P.~Steinberg, \emph{{Heavy-ion collisions at the LHC}}, \href{https://doi.org/10.1016/j.ppnp.2014.05.001}{\emph{Prog. Part. Nucl. Phys.} {\bfseries 77} (2014) 70}.

\bibitem{ALICE:2012mj}
{\scshape ALICE} collaboration, \emph{{Transverse momentum distribution and nuclear modification factor of charged particles in $p$-Pb collisions at $\sqrt{s_{NN}}=5.02$ TeV}}, \href{https://doi.org/10.1103/PhysRevLett.110.082302}{\emph{Phys. Rev. Lett.} {\bfseries 110} (2013) 082302} [\href{https://arxiv.org/abs/1210.4520}{{\ttfamily 1210.4520}}].

\bibitem{CMS:2016_charged_particle_nuclear_mod_PbPb_and_pPb}
{\scshape CMS} collaboration, \emph{{Charged-particle nuclear modification factors in PbPb and pPb collisions at $ \sqrt{s_{\mathrm{N}\;\mathrm{N}}}=5.02 $ TeV}}, \href{https://doi.org/10.1007/JHEP04(2017)039}{\emph{JHEP} {\bfseries 04} (2017) 039} [\href{https://arxiv.org/abs/1611.01664}{{\ttfamily 1611.01664}}].

\bibitem{Aad_Centrality_and_Rapidity_Dependence_of_inclusive_jet_production_2015}
{\scshape ATLAS} collaboration, \emph{{Centrality and rapidity dependence of inclusive jet production in $\sqrt{s_\mathrm{NN}} = 5.02$ TeV proton-lead collisions with the ATLAS detector}}, \href{https://doi.org/10.1016/j.physletb.2015.07.023}{\emph{Phys. Lett. B} {\bfseries 748} (2015) 392} [\href{https://arxiv.org/abs/1412.4092}{{\ttfamily 1412.4092}}].

\bibitem{Adler_Absence_of_Suppresion_2003}
{\scshape PHENIX} collaboration, \emph{{Absence of suppression in particle production at large transverse momentum in S(NN)**(1/2) = 200-GeV d + Au collisions}}, \href{https://doi.org/10.1103/PhysRevLett.91.072303}{\emph{Phys. Rev. Lett.} {\bfseries 91} (2003) 072303} [\href{https://arxiv.org/abs/nucl-ex/0306021}{{\ttfamily nucl-ex/0306021}}].

\bibitem{ATLAS:2022_Storng_constraints_on_Jet_quenching_in_Centrality_Dependent_pPb}
{\scshape ATLAS} collaboration, \emph{{Strong Constraints on Jet Quenching in Centrality-Dependent p+Pb Collisions at 5.02~TeV from ATLAS}}, \href{https://doi.org/10.1103/PhysRevLett.131.072301}{\emph{Phys. Rev. Lett.} {\bfseries 131} (2023) 072301} [\href{https://arxiv.org/abs/2206.01138}{{\ttfamily 2206.01138}}].

\bibitem{Soudi_Soft_Hard_Framework_2025}
{\scshape JETSCAPE} collaboration, \emph{{Soft-hard framework with exact four-momentum conservation for small systems}}, \href{https://doi.org/10.1103/r8jt-1xpk}{\emph{Phys. Rev. C} {\bfseries 112} (2025) 014905} [\href{https://arxiv.org/abs/2407.17443}{{\ttfamily 2407.17443}}].

\bibitem{Kordell_Color_Transparency_or_Energy_Conservation_2018}
M.~Kordell and A.~Majumder, \emph{Jets in $d(p)\ensuremath{-}a$ collisions: Color transparency or energy conservation}, \href{https://doi.org/10.1103/PhysRevC.97.054904}{\emph{Physical Review C} {\bfseries 97} (2018) 054904}.

\bibitem{Abdulameer_Disentangling_Centrality_Bias_2025}
{\scshape PHENIX} collaboration, \emph{{Disentangling Centrality Bias and Final-State Effects in the Production of High-pT Neutral Pions Using Direct Photon in d+Au Collisions at sNN=200{\,}{\,}GeV}}, \href{https://doi.org/10.1103/PhysRevLett.134.022302}{\emph{Phys. Rev. Lett.} {\bfseries 134} (2025) 022302} [\href{https://arxiv.org/abs/2303.12899}{{\ttfamily 2303.12899}}].

\bibitem{Heinz:2011_energy_dependent_growth_of_the_nucleon_and_hydrodynamic_initial_conditions}
U.~Heinz and J.~S. Moreland, \emph{{Energy dependent growth of the nucleon and hydrodynamic initial conditions}}, \href{https://doi.org/10.1103/PhysRevC.84.054905}{\emph{Phys. Rev. C} {\bfseries 84} (2011) 054905} [\href{https://arxiv.org/abs/1108.5379}{{\ttfamily 1108.5379}}].

\bibitem{Bierlich_Pythia_physics_guide_2022}
C.~Bierlich et~al., \emph{{A comprehensive guide to the physics and usage of PYTHIA 8.3}}, \href{https://doi.org/10.21468/SciPostPhysCodeb.8}{\emph{SciPost Phys. Codeb.} {\bfseries 2022} (2022) 8} [\href{https://arxiv.org/abs/2203.11601}{{\ttfamily 2203.11601}}].

\bibitem{Sjöstrand_MPI_1987}
T.~Sjöstrand and M.~van Zijl, \emph{A multiple-interaction model for the event structure in hadron collisions}, \href{https://doi.org/10.1103/PhysRevD.36.2019}{\emph{Physical Review D} {\bfseries 36} (1987) 2019–2041}.

\bibitem{Kumar_Inclusive_jet_and_hadron_suppression_2023}
{\scshape JETSCAPE} collaboration, \emph{{Inclusive jet and hadron suppression in a multistage approach}}, \href{https://doi.org/10.1103/PhysRevC.107.034911}{\emph{Phys. Rev. C} {\bfseries 107} (2023) 034911} [\href{https://arxiv.org/abs/2204.01163}{{\ttfamily 2204.01163}}].

\bibitem{Majumder_Incorporating_space-time_within_medium-modified_jet-event_generators_2013}
A.~Majumder, \emph{Incorporating space-time within medium-modified jet-event generators}, \href{https://doi.org/10.1103/PhysRevC.88.014909}{\emph{Physical Review C} {\bfseries 88} (2013) 014909}.

\bibitem{Cao_Majumder_Nuclear_modification_of_leading_hadrons_and_jets_2020}
S.~Cao and A.~Majumder, \emph{Nuclear modification of leading hadrons and jets within a virtuality ordered parton shower}, \href{https://doi.org/10.1103/PhysRevC.101.024903}{\emph{Physical Review C} {\bfseries 101} (2020) 024903}.

\bibitem{Cao_Multistage_Monte_Carlo_simulartion_of_jet_modification_2017}
{\scshape JETSCAPE} collaboration, \emph{{Multistage Monte-Carlo simulation of jet modification in a static medium}}, \href{https://doi.org/10.1103/PhysRevC.96.024909}{\emph{Phys. Rev. C} {\bfseries 96} (2017) 024909} [\href{https://arxiv.org/abs/1705.00050}{{\ttfamily 1705.00050}}].

\bibitem{Andersson_Parton_fragmentation_and_string_dynamics_1983}
B.~Andersson, G.~Gustafson, G.~Ingelman and T.~Sjöstrand, \emph{Parton fragmentation and string dynamics}, \href{https://doi.org/10.1016/0370-1573(83)90080-7}{\emph{Physics Reports} {\bfseries 97} (1983) 31–145}.

\bibitem{Sjöstrand_Jet_fragmentaion_of_muultiparton_configuration_1984}
T.~Sjöstrand, \emph{Jet fragmentation of multiparton configurations in a string framework}, \href{https://doi.org/10.1016/0550-3213(84)90607-2}{\emph{Nuclear Physics B} {\bfseries 248} (1984) 469–502}.

\bibitem{Shen_Longitudinal_dynamics_and_particle_production_2022}
C.~Shen and B.~Schenke, \emph{Longitudinal dynamics and particle production in relativistic nuclear collisions}, \href{https://doi.org/10.1103/PhysRevC.105.064905}{\emph{Physical Review C} {\bfseries 105} (2022) 064905}.

\bibitem{Shen_Schenke_2018}
C.~Shen and B.~Schenke, \emph{{Dynamical initial state model for relativistic heavy-ion collisions}}, \href{https://doi.org/10.1103/PhysRevC.97.024907}{\emph{Phys. Rev. C} {\bfseries 97} (2018) 024907} [\href{https://arxiv.org/abs/1710.00881}{{\ttfamily 1710.00881}}].

\bibitem{Cooper:1974_comment_on_single_particle_distribution_in_hydro}
F.~Cooper and G.~Frye, \emph{{Comment on the Single Particle Distribution in the Hydrodynamic and Statistical Thermodynamic Models of Multiparticle Production}}, \href{https://doi.org/10.1103/PhysRevD.10.186}{\emph{Phys. Rev. D} {\bfseries 10} (1974) 186}.

\bibitem{Weil_Particle_production_and_equilibrium_...SMASH_2016}
{\scshape SMASH} collaboration, \emph{{Particle production and equilibrium properties within a new hadron transport approach for heavy-ion collisions}}, \href{https://doi.org/10.1103/PhysRevC.94.054905}{\emph{Phys. Rev. C} {\bfseries 94} (2016) 054905} [\href{https://arxiv.org/abs/1606.06642}{{\ttfamily 1606.06642}}].

\bibitem{Mankolli_Longitudinal_Dynamics_of_Large_and_Small_Systems_2026}
{\scshape JETSCAPE} collaboration, \emph{{Longitudinal dynamics of large and small systems from a 3D Bayesian calibration of RHIC top-energy collision data}}, \href{https://doi.org/10.1103/7kjw-vfgp}{\emph{Phys. Rev. C} {\bfseries 114} (2026) 014905} [\href{https://arxiv.org/abs/2601.17234}{{\ttfamily 2601.17234}}].

\bibitem{PHENIX:2018_eta_dist_of_particle_production_and_elliptic_flow}
{\scshape PHENIX} collaboration, \emph{{Pseudorapidity Dependence of Particle Production and Elliptic Flow in Asymmetric Nuclear Collisions of $p+$Al, $p+$Au, $d+$Au, and $^{3}$He$+$Au at $\sqrt{s_{_{NN}}}=200$ GeV}}, \href{https://doi.org/10.1103/PhysRevLett.121.222301}{\emph{Phys. Rev. Lett.} {\bfseries 121} (2018) 222301} [\href{https://arxiv.org/abs/1807.11928}{{\ttfamily 1807.11928}}].

\end{thebibliography}\endgroup
\nocite{*}

\end{document}